\documentclass[aps,prl,twocolumn,floatfix]{revtex4-2}
\usepackage{amsmath,amssymb,graphicx,mathrsfs,booktabs,array}
\usepackage[colorlinks=true,linkcolor=blue,citecolor=blue,urlcolor=blue]{hyperref}
\newcommand{\Wb}{\overline{\mathcal W}}
\newcommand{\Phb}{\overline\Phi}
\newcommand{\p}{\partial}
\newcommand{\pb}{\bar\partial}
\newcommand{\half}{\tfrac12}
\newcommand{\cW}{\mathcal W}
\newcommand{\cR}{\mathcal R}
\newcommand{\eps}{\varepsilon}
\newcommand{\qh}{\hat q}
\newcommand{\ha}{{\hat\alpha}}
\newcommand{\vh}{\hat\varphi}
\newcommand{\vs}{\varsigma}
\newcommand{\vsb}{\bar\varsigma}
\newcommand{\Db}{\bar D}
\newcolumntype{L}[1]{>{\raggedright\arraybackslash}p{#1}}
\newcommand{\head}[1]{\par\textit{#1}---\ignorespaces}
\newcommand{\eqprefix}[1]{\setcounter{equation}{0}%
  \renewcommand{\theequation}{#1\arabic{equation}}%
  \renewcommand{\theHequation}{#1.\arabic{equation}}}

\begin{document}

\title{Deformations of $\mathcal{N}=2$ JT Gravity: Black Holes, the Index, and Defects}

\author{Matthew Heydeman}
\email{mheydeman@fas.harvard.edu}
\affiliation{Department of Physics, Harvard University, Cambridge, MA, USA}

\begin{abstract}
We study two-dimensional $\mathcal{N}=2$ dilaton supergravity with a general superpotential $\mathcal{W}$, the supersymmetric counterpart of JT gravity with a deformed dilaton potential. The semi-classical disk partition function is the extremum of a simple function of $\mathcal{W}$, and describes the thermodynamics of a near-BPS black hole. With supersymmetric boundary conditions, the partition function has supersymmetric saddle points at the zeros of $\mathcal{W}$, generically at non-zero temperature, corresponding to complex solutions that compute the index. An important application is an exponential in $\mathcal{W}$, which describes a gas of supersymmetric defects known from the matrix model of $\mathcal{N}=2$ JT gravity, whose disk amplitude we reproduce at first order. Generic (non-supersymmetric) defects correspond to D-term deformations, which do not affect the index at first order.
\end{abstract}

\maketitle

\head{Introduction}Jackiw--Teitelboim (JT) gravity \cite{Almheiri:2014cka,Maldacena:2016upp,Engelsoy:2016xyb} is the simplest model of a near-extremal black hole, and it is dual to a matrix model \cite{Saad:2019lba}. This theory has a natural generalization in which the dilaton potential is arbitrary,
\begin{equation}\label{eq:witten}
I=-\frac12\int d^2x\sqrt g\,\big(\phi R+W(\phi)\big),\quad W=2\phi+U(\phi).
\end{equation}
The black holes of this theory, their thermodynamics and their phase transitions can be read off from the potential, as shown by Witten \cite{Witten:2020ert}. A general class of potentials can be built from the special $U=\eps\,e^{-\xi\phi}$, which describes JT gravity with a gas of conical defects of deficit angle $\xi$, and it is again dual to a matrix model \cite{Witten:2020wvy,Maxfield:2020ale,Turiaci:2020fjj,Eberhardt:2023rzz}.

$\mathcal N=2$ JT supergravity, whose boundary theory is the $\mathcal N=2$ super-Schwarzian \cite{Fu:2016vas,Stanford:2017thb,Mertens:2017mtv}, arises in the near-BPS limit of supersymmetric black holes in anti-de Sitter space \cite{Forste:2020xwx,Boruch:2022tno,Heydeman:2024fgk,Heydeman:2024ezi}, as its $\mathcal N=4$ counterpart does in flat space \cite{Heydeman:2020hhw}; this can further be extended with more supersymmetry as in \cite{Heydeman:2025vcc,Heydeman:2025fde}. The $\mathcal{N} =2$ case contains the metric and a $U(1)_R$ gauge field, and has a matrix model found by Turiaci and Witten \cite{Turiaci:2023jfa}, following the $\mathcal N=1$ case \cite{Stanford:2019vob}; see also \cite{Johnson:2023ofr,Johnson:2025oty}. They also consider a gas of defects labeled by an opening angle and an R-symmetry holonomy. A special one-parameter family of these defects is supersymmetric and changes the number of BPS states; such defects appeared earlier for $\mathcal N=4$ in \cite{Iliesiu:2022kny}, and for $\mathcal N=2$ also later in \cite{Boruch:2023trc}. They remark (see also a comment in \cite{Chang:2024lxt}) that the gas should correspond to a dilaton potential that depends on both the dilaton and the scalar of the $U(1)_R$ gauge multiplet. However, the authors of \cite{Turiaci:2023jfa} leave the question open because they do not work with the explicit $\mathcal N=2$ action. This is known to be possible in the $\mathcal N=1$ case, analyzed in \cite{Rosso:2021orf}. 

In this Letter we study the gravity side explicitly for $\mathcal N=2$ with a general superpotential. Beyond general interest in solvable models of gravity, our results are motivated by the fact that supersymmetric black holes in higher dimensions reduce to dilaton gravity with a potential that is linear only near the horizon, and models such as $\mathcal N=2$ SYK \cite{Fu:2016vas,Heydeman:2022lse,Heydeman:2024ohc} are not dual to pure JT supergravity; their BPS spectrum for example, is different \cite{Turiaci:2023jfa}. Thus models of our type are more realistic from the point of view of black holes in string theory and holography. We take the superspace action of \cite{Forste:2017apw} and replace the term $2\Phi$ that gives JT gravity by a holomorphic superpotential $\cW(\Phi)$. The Euclidean path integral at a fixed R-symmetry chemical potential has saddle points at imaginary R-charge. We evaluate the action of these saddles and obtain the classical disk partition function \eqref{eq:disk} and thermodynamics. When the partition function is specialized to an index, it has supersymmetric saddle points at the zeros of $\cW$ \eqref{eq:index}; at the outermost real zero the saddle point is a smooth black hole at non-zero temperature. An exponential in $\cW$, with its conjugate in $\Wb$, produces the supersymmetric defects of \cite{Turiaci:2023jfa}, with the same disk amplitude at first order, and we further argue their generic defects correspond to D-terms. The classical action is not new, and is contained in the models of \cite{Nelson:1993vm}; the general solution and the statement that the energy vanishes on supersymmetric solutions are in \cite{Bergamin:2004sr,Bergamin:2004na}; see also \cite{Cardenas:2018krd,Fan:2021bwt}. In \cite{Bergamin:2003mh,Bergamin:2004na} the fields are real, and supersymmetric black holes are extremal, as is standard. But our saddle points of the index are not of that kind, and correspond to complex saddles. Derivations are in the End Matter and in the Supplemental Material (SM).

\head{The model}We take the bulk action and the gravitational boundary term $-\oint\!\sqrt h\,\phi\,(K-1)$ of \cite{Witten:2020ert}, in Euclidean signature with weight $e^{-I}$ and $R=-2$ on AdS$_2$. The inverse temperature $\beta$, the chemical potential $\alpha$ and all matrix-model quantities are those of \cite{Turiaci:2023jfa}. In particular $\beta=L/2\phi_b$ for a boundary of length $L$ on which the dilaton takes the large value $\phi_b$. The temperature $T=1/\beta$ and the energy $E$ conjugate to $\beta$ are then twice those of \cite{Witten:2020ert}.

The fields are the $\mathcal N=(2,2)$ supergravity multiplet, which contains the metric, a gauge field $a$ for the R-symmetry, the gravitini and auxiliary fields, and a chiral multiplet $\Phi$ that contains the dilaton, with its antichiral partner $\Phb$. In the superspace of \cite{Forste:2017apw}, with chiral density $\mathcal E^{-1}$ and chiral curvature superfield $\cR$, the action is
\begin{equation}\label{eq:superspace}
\begin{aligned}
I={}&-i\int d^2x\,d^2\theta\;\mathcal E^{-1}\,\big[\Phi\,\cR+\cW(\Phi)\big]\\
&-i\int d^2x\,d^2\bar\theta\;\overline{\mathcal E}^{-1}\,\big[\Phb\,\overline\cR+\Wb(\Phb)\big].
\end{aligned}
\end{equation}
We write the lowest components of the dilaton multiplet as $\Phi=\phi-\frac i2b$ and $\Phb=\phi+\frac i2b$. After the auxiliary fields are eliminated (SM, Sec.~\ref{sm:reduction}), the bosonic action is
\begin{equation}\label{eq:bos}
\begin{gathered}
I_{\rm bos}=-\frac12\int d^2x\sqrt g\,\big(\phi R+W(\phi,b)\big)+i\!\int b\,da,\\
W=\frac14\big[\cW\,\Wb'+\Wb\,\cW'\big]=\frac14\,\p_\phi\big(\cW\Wb\big)\Big|_{b} ,
\end{gathered}
\end{equation}
with $\cW=\cW(\Phi)$ and $\Wb=\Wb(\Phb)$; primes are derivatives with respect to the argument. For $\cW=2\Phi$ one has $\cW\Wb=4\phi^2+b^2$ and $W=2\phi$, which is JT gravity together with a $U(1)$ BF theory, as in \cite{Turiaci:2023jfa}. For general $\cW$ the potential depends on $b$ as anticipated there, and it is bilinear in $\cW$. The bilinearity is important for some conclusions below.

In Lorentzian signature, and on any state of definite R-charge, $\phi$ and $b$ are real: $\Phb$ is the complex conjugate of $\Phi$, $\Wb$ is the conjugate function of $\cW$, and $\cW\Wb=|\cW|^2$. The Euclidean path integral keeps this relation between the two functions. As usual in JT gravity, $\phi$ is integrated along the imaginary direction \cite{Witten:2020wvy}. The saddle points, however, are complex: $b$ is the momentum conjugate to the holonomy of $a$, like the electric field of two-dimensional Maxwell theory, so it measures the R-charge, and the partition function at a fixed chemical potential $\alpha$ is a Fourier transform over $b$, whose saddle point for real $\alpha$ is at imaginary $b$, as for a Gaussian integral. At such a saddle point it is crucial that the values of $\Phi$ and $\Phb$ are independent and are not complex conjugates. For JT gravity, and for the saddle points connected to it, both values are real; then the metric, the dilaton and the action are real and only $b$ is imaginary (for $\cW$ with real coefficients).

\head{Black holes and the disk}The equation of motion of $a$ says that $b$ is constant. In the gauge $ds^2=A(r)\,dt^2+dr^2/A(r)$, $\phi=r$, the remaining equations reduce to $A'=W$ \cite{Witten:2020ert}, so that
\begin{equation}\label{eq:bh}
A(r)=\frac14\Big[(\cW\Wb)(r)-(\cW\Wb)(r_h)\Big],
\end{equation}
where $(\cW\Wb)(r)=\cW(r-\frac i2b)\,\Wb(r+\frac i2b)$. This is the solution of \cite{Bergamin:2004na} in the present variables. It is a black hole with horizon at $r_h=\phi_h$ if $A>0$ for $r>r_h$. In this gauge $L/\phi_b$ is the period of $t$, so $t\sim t+2\beta$, and smoothness at the horizon gives
\begin{equation}\label{eq:TS}
T=\frac1\beta=\frac{\p_\phi(\cW\Wb)}{8\pi}\bigg|_{\phi_h},\qquad S=S_0+2\pi\phi_h .
\end{equation}
The equation of motion of $b$ gives $a_t(r)=\mu+\frac i8\,\p_b(\cW\Wb)(r)$. This is regular at the horizon only if $a_t(r_h)=0$, that is,
\begin{equation}\label{eq:mu}
\mu=\frac1{16}\big(\cW\,\Wb'-\cW'\,\Wb\big)\Big|_{r_h}.
\end{equation}

The gauge sector needs a boundary term for the variational principle. We take
\begin{equation}\label{eq:bdy}
I_{\rm bdy}=-\oint\!\sqrt h\,\phi\,(K-1)-\frac18\oint dt\,b^2 ,
\end{equation}
for which the quantity held fixed at the boundary is $a_t-\frac i4b=\mu$, and we define $\ha=2\beta\mu$, its integral around the boundary circle. This is the R-symmetry phase acquired by the supercharges around the thermal circle, in addition to the sign they acquire as fermions. In the conventions of \cite{Turiaci:2023jfa}, where the partition function is ${\rm Tr}\,e^{-\beta H+i\alpha k}$ with $\alpha$ the chemical potential for the R-charge $k$, one has $\ha=\qh\,(\alpha+2\pi n)$, where $\qh$, an odd integer, is the R-charge of the supercharge and $n$ is an integer. The boundary condition fixes $\alpha$ only modulo $2\pi$, and each $n$ is a distinct smooth solution with its own value of $b$, as in \cite{Turiaci:2023jfa}. The coefficient $-\frac18$ is determined by the bosonic part of the $\mathcal N=2$ Schwarzian action \cite{Fu:2016vas,Forste:2017apw}, in which the reparametrization mode and the R-symmetry phase have a fixed relative coefficient. As a check, it is the only value for which the JT partition function is independent of $\beta$ at $\ha=\pm\pi$, where it is an index (Appendix~A).

Evaluating the action on the solution, for any $\cW$ such that $\cW-2\Phi$ falls off faster than $1/\Phi$ we find (Appendix~A)
\begin{equation}\label{eq:onshell}
\begin{gathered}
-I=S_0+2\pi\phi_h-\beta E+i\,\ha\,b,\\
E=\frac14\,\cW(\Phi_h)\,\Wb(\Phb_h),
\end{gathered}
\end{equation}
with $\Phi_h=\phi_h-\frac i2b$ and $\Phb_h=\phi_h+\frac i2b$. This expression is stationary in $\phi_h$ precisely when the geometry is smooth \eqref{eq:TS}, and stationary in $b$ precisely when the gauge field is regular \eqref{eq:mu}. Hence $dE=T\,dS+(i\ha/\beta)\,db$. Comparing $e^{i\ha b}$ with $e^{i\alpha k}$, the R-charge is $\qh\,b$ and its chemical potential is $i\alpha/\beta$, as in \cite{Turiaci:2023jfa}. Up to a factor, $E$ is the conserved Casimir function $C$ of \cite{Bergamin:2004sr,Bergamin:2004na}: $E=-\frac14C$, with $C=4(\nabla\phi)^2-\cW\Wb$ on bosonic solutions. In terms of $\Phi_h$ and $\Phb_h$, Eq.~\eqref{eq:onshell} becomes
\begin{equation}\label{eq:disk}
\begin{aligned}
\log Z_{\rm disk}(\beta,\ha)={}&S_0+\underset{\Phi,\Phb}{\rm ext}\Big[(\pi-\ha)\,\Phi+(\pi+\ha)\,\Phb\\
&\qquad\qquad-\frac\beta4\,\cW(\Phi)\,\Wb(\Phb)\Big],
\end{aligned}
\end{equation}
where ``ext'' is the value at a stationary point. It gives the classical exponent and not the one-loop factor. For JT gravity the saddle is at $\Phi_h=(\pi+\ha)/\beta$, $\Phb_h=(\pi-\ha)/\beta$, and
\begin{equation}\label{eq:JT}
\log Z^{\rm JT}_{\rm disk}=S_0+\frac{\pi^2-\ha^2}{\beta},
\end{equation}
the exponent of the $\mathcal N=2$ JT disk \cite{Stanford:2017thb,Turiaci:2023jfa}.

\head{Supersymmetric black holes and the index}Supersymmetric solutions are those with $C=0$ \cite{Bergamin:2004na}, that is,
\begin{equation}\label{eq:BPS}
(\nabla\phi)^2=\frac14\,\cW(\Phi)\,\Wb(\Phb),\qquad E=0 .
\end{equation}
For the black hole \eqref{eq:bh} this says that the horizon sits at a zero of $\cW$ or of $\Wb$; the $\mathcal N=1$ analogue is in \cite{Bergamin:2007zm}. If $b$ is real and $\Wb$ is the conjugate function, both vanish together; these solutions are isolated and extremal, and they are the BPS solutions of \cite{Bergamin:2004na}. If instead $b$ is imaginary, so that $\Phi$ and $\Phb$ are independent, it is enough that $\cW$ vanishes at the horizon while $\Wb$ does not. Then \eqref{eq:TS} and \eqref{eq:mu} give
\begin{equation}\label{eq:global}
T=\frac{\cW'\,\Wb}{8\pi}\bigg|_{r_h}\neq0,\qquad \ha=2\beta\mu=-\pi .
\end{equation}
The geometry is a smooth cigar at non-zero temperature, with $A=\frac14\cW\Wb$ vanishing linearly at the horizon. This is outside the statement that supersymmetric black holes of these models are extremal \cite{Bergamin:2004na}, proved for $\mathcal N=(1,1)$ in \cite{Bergamin:2003mh}, which assumes real fields. Here the metric and the dilaton are real, for a real zero of $\cW$, and only $b$ is imaginary. The solution preserves half of the supersymmetry for any $\cW$. In the notation of the SM, Sec.~\ref{sm:susy}, one of it's two Killing spinors is
\begin{equation}\label{eq:killingmain}
(\epsilon^+,\epsilon^{\dot-})=e^{i\mu t}\Big(\cW(\Phi)^{1/2},\ \Wb(\Phb)^{1/2}\Big),
\end{equation}
with $\Phi=r-\frac i2b$, and the other is given in \eqref{eq:killing}. Since $2\beta\mu=-\pi$ they are antiperiodic around the thermal circle in this frame, as a spinor that is smooth at the tip of the cigar must be. For JT gravity, configurations with $C=0$ and R-symmetry holonomy at finite $\beta$ appear in the first-order formulation of \cite{Cardenas:2018krd}, where they are called BPS-like. In the notation of that paper they have integer $n=m$, whereas the smooth cigar has $n=\frac12$.

These solutions are the saddle points of an index. At $\ha=-\pi$ the bracket in \eqref{eq:disk} is $2\pi\Phi-\frac\beta4\cW\Wb$, and varying $\Phb$ gives $\cW(\Phi)\,\Wb'(\Phb)=0$. On the branch $\cW(\Phi)=0$,
\begin{equation}\label{eq:index}
\log Z_{\rm disk}\Big|_{\ha=-\pi}=S_0+2\pi\Phi_*,\qquad \cW(\Phi_*)=0,
\end{equation}
for every $\beta$; varying $\Phi$ only fixes $\Phb_h$ in terms of $\beta$. At $\ha=+\pi$ the same holds with a zero of $\Wb$. So each zero of the superpotential gives a supersymmetric saddle point, and $e^{S_0+2\pi\Phi_*}$ is its classical contribution to the index. It is a smooth black hole only at the outermost real zero: at an inner real zero $A$ vanishes again outside the horizon, and at a complex zero the metric is complex. These are the two-dimensional counterparts of the temperature-independent saddles of the gravitational index in higher dimensions (see e.g.\ \cite{Cabo-Bizet:2018ehj,Iliesiu:2021are,Boruch:2023gfn} and references therein). The classical analysis does not decide which saddle points contribute. In JT gravity the one-loop factor of the saddle point labeled by $n$ is proportional to $\cos\frac\ha2\,/(1-\ha^2/\pi^2)$ \cite{Stanford:2017thb,Turiaci:2023jfa} (Appendix~A). When the supercharges are periodic it vanishes for every $n$ except those with $\ha=\pm\pi$, and the saddle points that drop out are not supersymmetric. The other branch above, $\Wb'(\Phb)=0$, is of the same kind. We expect it to be removed in the same way, by fermion zero modes, but we have not derived this (see \cite{Kolanowski:2026gii,Kolanowski:2026ylt} for higher dimensions).

Near a simple zero, the expansion of \eqref{eq:disk} is the JT result \eqref{eq:JT} with $\beta$ replaced by $\frac\beta4\cW'(\Phi_*)\Wb'(\Phb_*)$ (SM, Sec.~\ref{sm:susy}). So at the outermost real zero the black hole has an $\mathcal N=2$ Schwarzian throat, with ground-state entropy $S_0+2\pi\Phi_*$.

\head{Supersymmetric defects}Now take
\begin{equation}\label{eq:Wdef}
\cW=2\Phi+\eps\,e^{-\xi\Phi},\qquad\Wb=2\Phb+\bar\eps\,e^{-\xi\Phb} .
\end{equation}
Here $\bar\eps$ is the complex conjugate of $\eps$, so that $\Wb$ is the conjugate function of $\cW$. Each of the two exponentials is a species of defect, and the two are related by a reversal of orientation. The amplitude (5.60) of \cite{Turiaci:2023jfa} is that of one species. We can compare with it because, at first order, the two terms contribute additively, see \eqref{eq:firstorder} below; a theory with only one type of defect would have a complex spectrum. Expanding in $\eps$ inserts $e^{-\xi\Phi}$ at a point $z_1$ in the JT path integral. Integrating out the dilaton multiplet, as for the conical defects of bosonic JT gravity \cite{Witten:2020wvy,Maxfield:2020ale}, then gives (SM, Sec.~\ref{sm:reduction})
\begin{equation}\label{eq:sources}
\sqrt g\,(R+2)=2\xi\,\delta^2(z-z_1),\quad F_{12}=\frac\xi2\,\delta^2(z-z_1),
\end{equation}
where $F_{12}$ is the coordinate component of $da$. This is a conical singularity of deficit angle $\xi$ that carries R-symmetry flux $\oint a=\xi/2$. A term $e^{-\xi\Phb}$ in $\Wb$ gives the same deficit and the opposite flux. In \cite{Turiaci:2023jfa} a defect is labeled by an opening angle $\gamma$ and an R-holonomy $e^{i\vh}$, and it is supersymmetric when $\gamma=2\pi-2|\vh|$. (We write $\vh$ for the combination that is $\qh\phi$ in their notation, since $\phi$ is our dilaton.) Comparing holonomies (Appendix~B),
\begin{equation}\label{eq:dict}
\gamma=2\pi-\xi,\qquad\vh=\mp\frac\xi2 ,
\end{equation}
with the upper sign for $\cW$ and the lower sign for $\Wb$, which satisfies this condition. So these F-term deformations produce exactly the family of defects that changes the number of BPS states. As mentioned previously, in \cite{Turiaci:2023jfa} the defects come in pairs of opposite orientation with complex-conjugate weights, so that the spectrum is real. Here, this is the statement that $\Wb$ is the conjugate function of $\cW$.

Since \eqref{eq:disk} is an extremum, its first-order change under a deformation is the deformation evaluated on the JT saddle,
\begin{equation}\label{eq:firstorder}
\begin{aligned}
\delta\log Z_{\rm disk}={}&-\frac12\,(\pi-\ha)\,\delta \cW\Big(\frac{\pi+\ha}\beta\Big)\\
&-\frac12\,(\pi+\ha)\,\delta\Wb\Big(\frac{\pi-\ha}\beta\Big).
\end{aligned}
\end{equation}
For the term in $\cW$ of \eqref{eq:Wdef},
\begin{equation}\label{eq:amp}
\delta\log Z_{\rm disk}=-\frac\pi2\,\eps\,\Big(1-\frac \ha\pi\Big)\,e^{-\xi(\pi+\ha)/\beta}.
\end{equation}
The amplitude of \cite{Turiaci:2023jfa} for a disk with one supersymmetric defect of weight $w$, their Eq.~(5.60), divided by their disk amplitude term by term in $n$, is (Appendix~B)
\begin{equation}\label{eq:ratio}
\frac{Z_{\rm defect}}{Z_{\rm disk}}\bigg|_n=w\,e^{-S_0}\,\Big(1-\frac \ha\pi\Big)\,e^{-\xi(\pi+\ha)/\beta}.
\end{equation}
This is \eqref{eq:amp} for all $\xi$, $\beta$ and $\ha$, with
\begin{equation}\label{eq:w}
w\,e^{-S_0}=-\frac\pi2\,\eps .
\end{equation}
The term in $\Wb$ agrees in the same way with the amplitude of the defect of opposite orientation, whose weight is the complex conjugate of $w$ (Appendix~B). The sum of the two obeys $\delta\log Z(-\ha)^*=\delta\log Z(\ha)$, the condition for a real spectrum, and neither term does so by itself. The prefactor $\pi-\ha$ is what distinguishes the supersymmetric defect of \cite{Turiaci:2023jfa} from a continuation of the trumpet. The origin of this comes from the auxiliary fields, and a plain exponential in the bosonic potential would not give this. However, the constant is not tested, because $w$ is a free parameter in \cite{Turiaci:2023jfa}. It appears as $w\,e^{-S_0}$ because their $w$ multiplies the defect amplitude without the factor $e^{S_0}$ of the disk; the coupling $\eps$ is of order one.

\head{BPS states and the zeros of $\cW$}For a real weight and both orientations, the number of BPS states of R-charge $k$ found in \cite{Turiaci:2023jfa} (see also \cite{Boruch:2023trc}) is
\begin{equation}\label{eq:TW563}
N_{\rm BPS}(k)=\frac{e^{S_0}}{4\pi^2}\,\big(1+2w\,e^{-S_0}\big)\cos\frac{\pi k}{\qh}\;\Theta(k),
\end{equation}
where $\Theta(k)=1$ for $|k|<\qh/2$ and $0$ for $|k|>\qh/2$. They state that this is exact in $w$ for sharp defects, $0<\gamma\leq\pi$, that is, $\pi\leq\xi<2\pi$: with a handle or a second defect there is a closed geodesic homotopic to the boundary, hence a trumpet, which does not contribute to the BPS states (compare \cite{Iliesiu:2021are} for $\mathcal N=4$). On the gravity side the zero of $\cW$ moves from the origin to $\Phi_*=-\frac\eps2+O(\eps^2)$, so by \eqref{eq:index} its contribution to the index is multiplied by
\begin{equation}\label{eq:BPSfactor}
e^{2\pi\Phi_*}=1-\pi\eps+O(\eps^2)=1+2w\,e^{-S_0}+O(\eps^2).
\end{equation}
This is the factor in \eqref{eq:TW563}. This is not an independent check, since it is \eqref{eq:amp} at $\ha=-\pi$; what we have added is the reading of the factor as the shift of a zero of the superpotential.

Beyond first order the principal zero alone does not reproduce $1+2w\,e^{-S_0}$: the series $e^{2\pi\Phi_*}=1-\pi\eps+\frac\pi2(\pi-\xi)\eps^2+\dots$ does not terminate. But $\cW$ has infinitely many zeros, $\Phi_j=\frac1\xi\,{\rm W}_j\big(\!-\!\frac{\xi\eps}2\big)$, where ${\rm W}_j$ are the branches of the Lambert function. At most two of them are real; the others are complex, with ${\rm Re}\,\Phi_j\to-\infty$. For $0<\xi<2\pi$ there is an exact identity (Appendix~C),
\begin{equation}\label{eq:allzeros}
\sum_j e^{2\pi\Phi_j}=1-2\pi\!\!\sum_{\substack{m\geq1\\ m\xi<2\pi}}\!\!\frac{(m\xi-2\pi)^{m-1}}{m!}\Big(\frac\eps2\Big)^m .
\end{equation}
The left-hand side is a sum over supersymmetric saddle points, the right-hand side a sum over the number $m$ of defects. Its $m$-th term contains the opening angle $2\pi-m\xi$ of $m$ merged defects, and the series stops when that angle would become negative. For sharp defects only $m=1$ contributes, and the right-hand side is $1-\pi\eps$ exactly. This suggests a conjecture: every zero of $\cW$ contributes to the index with weight one, so that the factor $1+2w\,e^{-S_0}$ in \eqref{eq:TW563} is $\sum_je^{2\pi\Phi_j}$. Stated in full, with $\Phb_j$ the zeros of $\Wb$, our conjecture is
\begin{equation}\label{eq:NBPS}
N_{\rm BPS}(k)=\frac{e^{S_0}\Theta(k)}{8\pi^2}\Big[e^{\frac{i\pi k}{\qh}}\!\sum_j\!e^{2\pi\Phi_j}\!+e^{-\frac{i\pi k}{\qh}}\!\sum_j\!e^{2\pi\Phb_j}\Big].
\end{equation}
The first sum is what the index sees at $\ha=-\pi$, and the second at $\ha=+\pi$. Since $\Wb$ is the conjugate function, the second sum is the complex conjugate of the first, and for real $\eps$ both are equal. For sharp defects the conjecture agrees with \eqref{eq:TW563} to all orders in $\eps$, provided the identification \eqref{eq:w} is exact, which we have shown only at first order. The agreement tests the truncation of the series, but not the weights of the individual zeros, which we have not derived. The same structure, with the same truncation, is known in bosonic JT gravity with defects \cite{Turiaci:2020fjj,Eberhardt:2023rzz,Kruthoff:2024gxc}.

For blunt defects, $\xi<\pi$, the identity has further terms, and the argument above does not apply: blunt defects can merge \cite{Turiaci:2020fjj,Eberhardt:2023rzz,Gu:2026nvp}, and then there is no such geodesic. In \cite{Boruch:2023trc} the statement is made without a restriction on the angle, in an application where the defects are sharp. Whether the further terms are present is not settled. Their size depends on the contact terms that define the gas: a term $\eps_2\,e^{-2\xi\Phi}$ in $\cW$ changes the coefficient of $\eps^2$. We consider this to be an interesting question for future work.

Complex zeros also have a meaning at real charge, where $E=\frac14|\cW(\phi_h-\frac i2b)|^2$: a zero $\Phi_j$ that is the outermost on the line ${\rm Im}\,\Phi=-b_j/2$ is the horizon of an extremal supersymmetric black hole of charge $b_j=-2\,{\rm Im}\,\Phi_j$ and entropy $S_0+2\pi\,{\rm Re}\,\Phi_j$. This reading is purely classical. It requires $\xi\ll1$, the limit of very blunt defects \cite{Kruthoff:2024gxc}, and $|b_j|\gg1$, and it does not carry over to sharp defects, for which BPS states exist only for $|b|<\frac12$ \eqref{eq:TW563}.

\head{Generic defects}The generic defects of \cite{Turiaci:2023jfa} have independent opening angle and holonomy. By the argument that led to \eqref{eq:sources}, such a defect is an insertion $e^{-\xi_1\Phi-\xi_2\Phb}$ with both exponents non-zero. This is not holomorphic, so it cannot come from $\cW$ or $\Wb$: deforming both only adds a holomorphic and an antiholomorphic insertion. Instead, it comes from a different type of supersymmetric deformation, a full-superspace term $I_D=\int d^2x\,d^4\theta\,E^{-1}K(\Phi,\Phb)$, which is already present in \cite{Nelson:1993vm}. After the auxiliary fields are eliminated, and up to a total derivative, its bosonic part is (SM, Sec.~\ref{sm:dterms})
\begin{equation}\label{eq:Dterm}
\frac{\sqrt g}{16}\;\p_\Phi\p_{\Phb}K\;\Big[4\,\nabla\Phi\!\cdot\!\nabla\Phb-\cW\Wb\Big]=\frac{\sqrt g}{16}\;\p_\Phi\p_{\Phb}K\;C .
\end{equation}
It is proportional to the conserved quantity $C$, and therefore vanishes on supersymmetric solutions. For $K=\kappa\,e^{-\xi_1\Phi-\xi_2\Phb}$ the insertion is a defect of deficit angle $\xi_1+\xi_2$ and R-flux $\half(\xi_1-\xi_2)$, which are independent. Its first-order disk amplitude,
\begin{equation}\label{eq:Damp}
\delta\log Z_{\rm disk}=\frac{\kappa\,\xi_1\xi_2}{2(\xi_1+\xi_2)}\;\beta\,\Phi_h\Phb_h\;e^{-\xi_1\Phi_h-\xi_2\Phb_h},
\end{equation}
with $\Phi_h$, $\Phb_h$ the JT values above, has the dependence on $\beta$ and $\ha$ of the generic one-defect amplitude of \cite{Turiaci:2023jfa}, up to a factor $e^{\xi_1\xi_2/\beta}$ that is the classical back-reaction of the defect (SM, Sec.~\ref{sm:dterms}). The amplitude \eqref{eq:Damp} vanishes as $\beta\to\infty$ for every $\ha$, whereas \eqref{eq:amp} tends to a constant. So at first order D-terms do not change the number of BPS states, in agreement with \cite{Turiaci:2023jfa}. These statements are for the bosonic sector.

\head{Discussion}We have used, and not rederived, the boundary dynamics of $\mathcal N=2$ JT gravity. Since $\cW\to2\Phi$ near the boundary, the boundary conditions and the asymptotic symmetries are those of JT gravity, whose boundary action is the $\mathcal N=2$ super-Schwarzian \cite{Fu:2016vas}, obtained from two-dimensional supergravity in \cite{Forste:2017apw,Cardenas:2018krd}. Its partition function \cite{Stanford:2017thb,Mertens:2017mtv} gives the one-loop factor in \eqref{eq:TW37}. We did not construct the supersymmetric completion of the boundary terms. The bulk action above has no topological term for the R-symmetry gauge field. Such a term, the $\vartheta$-angle of \cite{Heydeman:2024fgk}, shifts the R-charges and appears as the parameter $\delta$ of \eqref{eq:TW37} \cite{Turiaci:2023jfa}; it drops out of the ratios used here.

Several questions are open. Which saddle points contribute, and with what one-loop factors, has not been derived here. This is needed to turn the first-order agreement with \cite{Turiaci:2023jfa} into a derivation and to decide the conjecture. The matrix-model side beyond first order in the weight \cite{Rosso:2021orf} and the phase structure \cite{Witten:2020ert} are also not yet studied. For black holes in higher dimensions, it would be interesting to determine which corrections to $\mathcal N=2$ JT gravity are F-terms, since at first order only these change the index.

\begin{acknowledgments}
We thank G.~J.~Turiaci for valuable discussions and useful comments on the draft. Part of this work was done at Harvard University and the Black Hole Initiative, which is funded in part by the Gordon and Betty Moore Foundation (Grant 8273.01) and the John Templeton Foundation (Grant 62286).
\end{acknowledgments}

\head{Use of AI tools}We acknowlege the extensive use of generative AI tools in the preparation and main results of this manuscript. Claude Fable 5.2, Opus 5.5, and Opus 5.6 were all used, both in the checking of formulas and in the writing of the draft. All formulas have been hand checked by the author, or through a computing algebra system. Appendices and supplemental materials are largely AI written and do not affect the main conclusions. The author accepts all responsibilities for the AI results in this letter.

\section*{End Matter}

\eqprefix{A}
\head{Appendix A: Boundary term and on-shell action}We orient the disk by $dt\wedge dr$, so that $\int b\,da=-\int dt\,dr\,b\,\p_ra_t$. The equation of motion of $b$ is then $\p_ra_t=\frac i2\,\p_b W$, which with \eqref{eq:bos} integrates to
\begin{equation}\label{eq:at}
\begin{gathered}
a_t(r)=\mu+\frac i8\,\p_b(\cW\Wb)(r),\\
\p_b(\cW\Wb)=\frac i2\big(\cW\,\Wb'-\cW'\,\Wb\big).
\end{gathered}
\end{equation}
The one-form $a_t\,dt$ is regular at the horizon only if $a_t(r_h)=0$, which is \eqref{eq:mu}. At large $r$, where $\cW\to2\Phi$, one has $a_t\to\mu+\frac i4b$. Consider a boundary term $c\oint dt\,b^2$ with a general coefficient. The boundary part of the variation of the action with respect to $a$ and $b$ is $-i\oint dt\,b\,\delta(a_t+2ic\,b)$, so the quantity held fixed is $a_t+2ic\,b$.

On the solution $\sqrt g=1$, $R=-A''$ and $W=A'$, so the bulk Lagrangian is a total derivative,
\begin{equation}\label{eq:totalder}
-\half\big(\phi R+W\big)=\frac{d}{dr}\Big[\half\,rA'-A\Big].
\end{equation}
With $t\sim t+2\beta$ and $A'(r_h)=2\pi/\beta$, the lower limit contributes $-\beta\,r_hA'(r_h)=-2\pi\phi_h$. At a cutoff $r_c$ the upper limit combines with the Gibbons--Hawking term, for which $\sqrt h=\sqrt A$ and $K=A'/2\sqrt A$, into $2\beta\big[r\sqrt A-A\big]_{r_c}$. If $\cW-2\Phi$ falls off faster than $1/\Phi$, then $A=r^2+\frac14\big[b^2-(\cW\Wb)(r_h)\big]+o(1)$ and
\begin{equation}\label{eq:cutoff}
2\beta\Big[r\sqrt A-A\Big]_{r_c}\longrightarrow\frac{\beta}4\Big[(\cW\Wb)(r_h)-b^2\Big].
\end{equation}
The gauge term is $i\int b\,da=-2i\beta\,b\,[a_t]_{r_h}^{\infty}=-2i\beta\mu\,b+\frac12\beta\,b^2$. Altogether
\begin{equation}\label{eq:Ic}
\begin{aligned}
I={}&-S_0-2\pi\phi_h+\frac{\beta}4\,(\cW\Wb)(r_h)\\
&-2i\beta\mu\,b+\Big(2c+\frac14\Big)\beta\,b^2 .
\end{aligned}
\end{equation}
For JT gravity $\cW\Wb=4r^2+b^2$, so \eqref{eq:mu} gives $\mu=-\frac i4b$ and $a_t$ vanishes identically. The quantity held fixed is then $2ic\,b$, which we call $\ha/2\beta$, and $\phi_h=\pi/\beta$. Then \eqref{eq:Ic} becomes
\begin{equation}\label{eq:JTc}
-I=S_0+\frac{\pi^2}{\beta}+\frac{\ha^2}{8c\,\beta}.
\end{equation}
At $\ha=\pm\pi$ the R-symmetry phase of the supercharges is $-1$ and cancels the sign they acquire as fermions, so the supercharges are periodic and the partition function is an index, which cannot depend on $\beta$. This requires $c=-\frac18$. The same value follows from the $\mathcal N=2$ Schwarzian action \cite{Fu:2016vas,Forste:2017apw}, whose bosonic part is ${\rm Sch}(f,\tau)-2s'^2$ up to a total derivative, with $\tau=t/2$ the boundary time and $e^{is}$ the R-symmetry phase: with $-I=\half\int_0^\beta d\tau\,({\rm Sch}-2s'^2)$, the saddle $f=\tan(\pi\tau/\beta)$, $s=\ha\tau/\beta$ gives $(\pi^2-\ha^2)/\beta$. Then the quantity held fixed is $a_t-\frac i4b=\mu$, $\ha=2\beta\mu$, and \eqref{eq:Ic} is \eqref{eq:onshell}. For $c=-\frac18$, Eq.~\eqref{eq:JTc} is \eqref{eq:JT}, the exponent of Eq.~(3.7) of \cite{Turiaci:2023jfa},
\begin{equation}\label{eq:TW37}
Z_{\rm disk}=e^{S_0}\sum_{n\in\mathbb Z}e^{2\pi in\delta}\,\frac{\qh\cos\frac \ha2}{2\pi^3\,(1-\ha^2/\pi^2)}\;e^{(\pi^2-\ha^2)/\beta},
\end{equation}
where $\ha=\qh(\alpha+2\pi n)$ and $\delta$ parametrizes the fractional part of the R-charges. The phase $e^{2\pi in\delta}$ is common to all the amplitudes used below and drops out of their ratios. The saddle-point equations of \eqref{eq:disk} are
\begin{equation}\label{eq:saddle}
\begin{aligned}
\pi-\ha&=\frac\beta4\,\cW'(\Phi_h)\,\Wb(\Phb_h),\\
\pi+\ha&=\frac\beta4\,\cW(\Phi_h)\,\Wb'(\Phb_h),
\end{aligned}
\end{equation}
which are \eqref{eq:TS} and \eqref{eq:mu}. For JT gravity at real charge $E=\phi_h^2+\frac14b^2\geq\frac14b^2$, which is the threshold $q^2/4\qh^2$ of \cite{Turiaci:2023jfa} for $b=q/\qh$; here $q$ is the mean charge of a supermultiplet.

\eqprefix{B}
\head{Appendix B: Defect amplitudes}\emph{Holonomy.} From \eqref{eq:sources}, the spin connection $\Omega$ and the gauge field have $\oint\Omega=-\xi$ and $\oint a=\frac\xi2$ around the defect. In the $sl(2|1)$ formulation the bosonic block of the connection is diagonal on a bosonic background, with entries built from $\half\Omega\mp a$, and its holonomy is conjugate to ${\rm diag}\big(e^{-i\xi},1,e^{-i\xi}\big)$. The holonomy of a defect in \cite{Turiaci:2023jfa}, their Eq.~(3.17) continued to geodesic length $i\gamma$, is ${\rm diag}\big(-e^{i\vh+i\gamma/2},-e^{i\vh-i\gamma/2},e^{2i\vh}\big)$. The two agree for \eqref{eq:dict} with the upper sign. For an insertion in $\Wb$ the flux is reversed and the lower sign applies.

\emph{Amplitude from the potential.} The result \eqref{eq:amp} can also be obtained by integrating the change of the potential over the JT disk. This integral over the position of the insertion is the classical form of the integral over the moduli of a disk with one defect \cite{Witten:2020wvy,Maxfield:2020ale}. From \eqref{eq:bos}, the term in $\cW$ gives $\delta W=\frac\eps2\,(1-\xi\Phb)\,e^{-\xi\Phi}$, so $-\delta I=\frac\eps4\int\!\sqrt g\,(1-\xi\Phb)\,e^{-\xi\Phi}$. On the JT saddle, in the coordinates $ds^2=d\rho^2+\sinh^2\!\rho\,d\psi^2$ of \cite{Witten:2020wvy}, $\Phi=(\pi\cosh\rho+\ha)/\beta$ and $\Phb=(\pi\cosh\rho-\ha)/\beta$. With $u=\cosh\rho$ and $\lambda=\xi\pi/\beta$,
\begin{equation}
\begin{aligned}
-\delta I&=\frac{\pi\eps}{2}\,e^{-\xi \ha/\beta}\int_1^\infty\!du\,\Big(1+\frac{\xi \ha}\beta-\lambda u\Big)e^{-\lambda u}\\
&=-\frac\pi2\,\eps\,\Big(1-\frac \ha\pi\Big)\,e^{-\xi(\pi+\ha)/\beta}.
\end{aligned}
\end{equation}
The term $-\xi\Phb$ in $\delta W$, which produces the prefactor, comes from the auxiliary fields.

\emph{Comparison.} Eq.~(5.60) of \cite{Turiaci:2023jfa} is
\begin{equation}\label{eq:TW560}
\begin{aligned}
Z_{\rm defect}={}&w\sum_{n\in\mathbb Z}e^{2\pi in\delta}\,\frac{\qh\cos\frac \ha2}{2\pi^3\,\big(1-{\rm sgn}(\vh)\,\frac \ha\pi\big)}\\
&\times\exp\Big[\frac{\gamma^2}{4\beta}-\frac{(\ha-\vh)^2}{\beta}\Big].
\end{aligned}
\end{equation}
With \eqref{eq:dict} and the upper sign, the exponent is $\big[\pi^2-\ha^2-\xi(\pi+\ha)\big]/\beta$ and ${\rm sgn}(\vh)=-1$. Dividing by \eqref{eq:TW37} term by term in $n$ gives \eqref{eq:ratio}. With the lower sign the ratio is $w\,e^{-S_0}\,(1+\frac \ha\pi)\,e^{-\xi(\pi-\ha)/\beta}$, which is the $\delta\Wb$ term of \eqref{eq:firstorder} for $\delta\Wb=\bar\eps\,e^{-\xi\Phb}$, with $w$ replaced by $-\frac\pi2\,\bar\eps\,e^{S_0}$. For $\bar\eps$ the complex conjugate of $\eps$ this is the complex-conjugate weight, as in \cite{Turiaci:2023jfa}.

\eqprefix{C}
\head{Appendix C: The sum over zeros}Let $\cW=2y+\eps\,e^{-\xi y}$ with $0<\xi<2\pi$ and $\eps$ complex, and consider
\begin{equation}\label{eq:contour}
J=\int\frac{dy}{2\pi i}\;e^{2\pi y}\,\frac{\cW'(y)}{\cW(y)}
\end{equation}
along a vertical line far enough to the right that $|\eps\,e^{-\xi y}/2y|<1$ on it; all the zeros of $\cW$ are then to its left. Closing the contour to the left, where $e^{2\pi y}$ decays and $\cW'/\cW\to-\xi$, gives $J=\sum_je^{2\pi\Phi_j}$, with the zeros counted with multiplicity; the sum converges because $|e^{2\pi\Phi_j}|\sim|j|^{-2\pi/\xi}$, and this is where the condition on $\xi$ enters. Alternatively, on the line one can expand
\begin{equation}
\log \cW=\log2y+\sum_{m\geq1}\frac{(-1)^{m+1}}{m}\Big(\frac\eps{2y}\Big)^m e^{-m\xi y}.
\end{equation}
The first term contributes $\int\frac{dy}{2\pi i}\,e^{2\pi y}/y=1$. After an integration by parts the $m$-th term is
\begin{equation}
-2\pi\,\frac{(-1)^{m+1}}{m}\Big(\frac\eps2\Big)^m\int\frac{dy}{2\pi i}\;\frac{e^{(2\pi-m\xi)y}}{y^m}.
\end{equation}
For $m\xi<2\pi$ the contour closes to the left and the residue at $y=0$ is $(2\pi-m\xi)^{m-1}/(m-1)!$. For $m\xi\geq2\pi$ it can be closed to the right, and the integral vanishes. Collecting signs gives \eqref{eq:allzeros}. The principal zero alone gives $e^{2\pi\Phi_*}=1-\pi\eps+\frac\pi2(\pi-\xi)\,\eps^2+\dots$, with $\Phi_*=-\frac\eps2-\frac{\xi\eps^2}4+\dots$; by Lagrange inversion, as used for defects in \cite{Maxfield:2020ale}, this is the series in \eqref{eq:allzeros} without the restriction $m\xi<2\pi$. The method is that of the contour representation of the string equation of JT gravity with defects \cite{Turiaci:2020fjj,Eberhardt:2023rzz}, where expanding under the integral gives a defect expansion that truncates in the same way; the relation between the roots enclosed by the contour and the truncation is discussed in \cite{Kruthoff:2024gxc}.

\clearpage
\onecolumngrid
\setcounter{section}{0}\setcounter{secnumdepth}{2}
\renewcommand{\thesection}{S\arabic{section}}
\renewcommand{\theHsection}{S.\arabic{section}}
\eqprefix{S}
\begin{center}
{\large\bfseries Supplemental Material}
\end{center}

\section{From superspace to components}\label{sm:reduction}

We use the superspace of \cite{Forste:2017apw}, with coordinates $(z,\theta^+,\bar\theta^+;\bar z,\theta^-,\bar\theta^-)$, $z=x^1+ix^2$, and flat derivatives $D_\pm$, $\Db_\pm$ that obey $\{D_+,\Db_+\}=\p_z$ and $\{D_-,\Db_-\}=\p_{\bar z}$. Below $\p=\p_z$ and $\pb=\p_{\bar z}$. In superconformal gauge the geometry is described by a chiral superfield $\sigma$, $\Db_\pm\sigma=0$, and an antichiral one $\bar\sigma$. The chiral curvature and density are
\begin{equation}\label{eq:appR}
\cR=4i\,e^{2\sigma}\,\Db_+\Db_-\bar\sigma,\qquad\mathcal E^{-1}=e^{-2\sigma},
\end{equation}
and similarly $\overline\cR=4i\,e^{2\bar\sigma}D_+D_-\sigma$ and $\overline{\mathcal E}^{-1}=e^{-2\bar\sigma}$. We normalize the Berezin integrals by $\int d^2\theta\,X=D_+D_-X|$, $\int d^2\bar\theta\,X=\Db_+\Db_-X|$ and $\int d^4\theta\,X=D_+D_-\Db_+\Db_-X|$, where the bar sets the $\theta$'s to zero; in this gauge the full superspace density is $E^{-1}=1$. We write the components as
\begin{equation}\label{eq:appcomp}
\sigma=\vs+\theta^+\psi_++\theta^-\psi_-+\theta^+\theta^-w,\qquad
\Phi=\Phi|+\theta^+\lambda_++\theta^-\lambda_-+\theta^+\theta^-B_{\rm f},
\end{equation}
in chiral coordinates, with barred components for $\bar\sigma$ and $\Phb$. (The auxiliary field $w$ appears only in this section and is not the weight of a defect.) The bosonic geometry is
\begin{equation}\label{eq:appgeom}
ds^2=4\,e^{-2(\vs+\vsb)}dz\,d\bar z,\qquad\sqrt g\,R=8\,\p\pb(\vs+\vsb),\qquad
F_{12}=-2\,\p\pb(\vs-\vsb),
\end{equation}
where $F_{12}$ is the coordinate component of the field strength $da$ of the R-symmetry gauge field.

With these definitions the chiral integrand of \eqref{eq:superspace} is $4i\,\Phi\,\Db_+\Db_-\bar\sigma+e^{-2\sigma}\cW(\Phi)$. Applying $D_+D_-$, setting the fermions to zero and adding the antichiral term gives the Lagrangian
\begin{equation}\label{eq:appL}
\mathcal L=4B_{\rm f}\bar w+4\bar B_{\rm f}w+i\,e^{-2\vs}\big(\cW'B_{\rm f}-2w\cW\big)
+i\,e^{-2\vsb}\big(\Wb'\bar B_{\rm f}-2\bar w\Wb\big)
-4\,\Phi\,\p\pb\vsb-4\,\Phb\,\p\pb\vs ,
\end{equation}
with $I=\int d^2x\,\mathcal L$. The auxiliary fields are determined by their equations of motion,
\begin{equation}\label{eq:appaux}
\bar w=-\tfrac i4\,e^{-2\vs}\,\cW',\qquad w=-\tfrac i4\,e^{-2\vsb}\,\Wb',\qquad
\bar B_{\rm f}=\tfrac i2\,e^{-2\vs}\,\cW,\qquad B_{\rm f}=\tfrac i2\,e^{-2\vsb}\,\Wb .
\end{equation}
Inserting them, the terms with $B_{\rm f}$ and $\bar B_{\rm f}$ cancel and the terms with $w$ and $\bar w$ give $-\half e^{-2(\vs+\vsb)}(\cW\Wb'+\Wb \cW')=-\half\sqrt g\,W$, with $W$ as in \eqref{eq:bos}. The last two terms of \eqref{eq:appL} are
\begin{equation}
-2(\Phi+\Phb)\,\p\pb(\vs+\vsb)+2(\Phi-\Phb)\,\p\pb(\vs-\vsb)=-\half\sqrt g\,\phi R+i\,b\,F_{12},
\end{equation}
by \eqref{eq:appgeom}. This is \eqref{eq:bos}. The covariant auxiliary fields used in Sec.~\ref{sm:susy} are $B=-e^{2\vsb}B_{\rm f}$ and $\bar B=-e^{2\vs}\bar B_{\rm f}$, so that on shell $B=-\frac i2\Wb$ and $\bar B=-\frac i2\cW$.

The sources \eqref{eq:sources} follow in the same way. For $\cW=2\Phi$ the Lagrangian is linear in $\Phi$ and $\Phb$, with $\mathcal L\supset-\Phi\,(4\p\pb\vsb+4i\,e^{-2\vs}w)-\Phb\,(4\p\pb\vs+4i\,e^{-2\vsb}\bar w)$, and $w=-\frac i2e^{-2\vsb}$, $\bar w=-\frac i2e^{-2\vs}$, so that $4i\,e^{-2\vs}w=\half\sqrt g$. An insertion of $e^{-\xi\Phi(z_1)}$ changes the constraint imposed by $\Phi$ to
\begin{equation}
4\,\p\pb\vsb+\half\sqrt g=\xi\,\delta^2(z-z_1),
\end{equation}
while that imposed by $\Phb$ is unchanged, $4\,\p\pb\vs+\half\sqrt g=0$. The sum and the difference of the two, with \eqref{eq:appgeom}, are the two equations in \eqref{eq:sources}.

\section{Supersymmetric solutions}\label{sm:susy}

On a bosonic background the supersymmetry variations of two of the dilatini are proportional to
\begin{equation}\label{eq:dilatini}
\epsilon^+B+\epsilon^{\dot-}\,\p_{\bar l}\Phi,\qquad\epsilon^+\,\p_l\Phb-\epsilon^{\dot-}\bar B ,
\end{equation}
where $\epsilon^\pm$, $\epsilon^{\dot\pm}$ are the four supersymmetry parameters, $\p_l$ and $\p_{\bar l}$ are derivatives along a complex frame $E^l$, $E^{\bar l}$, normalized so that $ds^2=4E^lE^{\bar l}$ and $(\nabla\phi)^2=\p_l\phi\,\p_{\bar l}\phi$, and $B=-\frac i2\Wb$, $\bar B=-\frac i2\cW$ are the auxiliary fields of Sec.~\ref{sm:reduction}. The other two variations are similar, with $(\epsilon^{\dot+},\epsilon^-)$. When $b$ is constant, a non-zero solution requires $\p_l\phi\,\p_{\bar l}\phi=-B\bar B$, which is \eqref{eq:BPS}. For the black hole \eqref{eq:bh} it says that $(\cW\Wb)(r_h)=0$ and $A=\frac14\cW\Wb$. The Killing spinors are
\begin{equation}\label{eq:killing}
(\epsilon^+,\epsilon^{\dot-})=e^{i\mu t}\big(\cW(\Phi)^{1/2},\ \Wb(\Phb)^{1/2}\big),\qquad
(\epsilon^{\dot+},\epsilon^-)=e^{-i\mu t}\big(\Wb(\Phb)^{1/2},\ \cW(\Phi)^{1/2}\big),
\end{equation}
with $\Phi=r-\frac i2b$ and $\mu$ the constant in \eqref{eq:at}. Half of the supersymmetry is preserved. For JT gravity these are two of the four Killing spinors of AdS$_2$. When $\cW$ vanishes at the horizon and $\Wb$ does not, $e^{2i\beta\mu}=-1$ by \eqref{eq:global}, so the Killing spinors are antiperiodic around the thermal circle in this frame, as a spinor that is smooth at the tip of the cigar must be.

Expanding \eqref{eq:disk} around a simple zero $\Phi_i$ of $\cW$ and a simple zero $\Phb_j$ of $\Wb$ gives the JT problem again with a rescaled temperature,
\begin{equation}\label{eq:throat}
\log Z\simeq S_0+\pi\big(\Phi_i+\Phb_j\big)-\ha\big(\Phi_i-\Phb_j\big)+\frac{\pi^2-\ha^2}{\beta_{ij}},\qquad\beta_{ij}=\frac\beta4\,\cW'(\Phi_i)\,\Wb'(\Phb_j).
\end{equation}
For a complex-conjugate pair that is the outermost on its line ${\rm Im}\,\Phi={\rm const}$, this is an $\mathcal N=2$ Schwarzian theory with ground-state entropy $S_0+2\pi\,{\rm Re}\,\Phi_i$, with the charge shifted by $b_i=-2\,{\rm Im}\,\Phi_i$, which acts like a $\theta$-angle, and with a coupling set by $|\cW'(\Phi_i)|^2$.

\section{D-terms}\label{sm:dterms}

Take $K=f(\Phi)\,g(\Phb)$ or a sum of such terms. With the measure of Sec.~\ref{sm:reduction}, and since $\Db_\pm\Phi=0$,
\begin{equation}
\big(D_+D_-\Db_+\Db_-K\big)\big|=f'g'\,B_{\rm f}\bar B_{\rm f}-f\,\p\pb g ,
\end{equation}
for vanishing fermions. Up to a total derivative, $-f\,\p\pb g=\half f'g'\,(\p\Phi\,\pb\Phb+\pb\Phi\,\p\Phb)=\frac{\sqrt g}4\,f'g'\,\nabla\Phi\!\cdot\!\nabla\Phb$. Also $B_{\rm f}\bar B_{\rm f}=\frac{\sqrt g}4B\bar B$. The D-term does not contain $w$ and $\bar w$, so their equations of motion still give the values of $B_{\rm f}$ and $\bar B_{\rm f}$ in \eqref{eq:appaux}; it is $w$ and $\bar w$ that change. Hence $B\bar B=-\frac14\cW\Wb$ also in the presence of the D-term, and this gives \eqref{eq:Dterm}. On a solution of the theory without the D-term $C$ is constant, so the first-order change of the disk partition function is $\delta\log Z_{\rm disk}=-\frac1{16}\,C\int\!\sqrt g\;\p_\Phi\p_{\Phb}K$.

For $K=\kappa\,e^{-\xi_1\Phi-\xi_2\Phb}$ the argument of Sec.~\ref{sm:reduction} gives sources $\xi_1$ and $\xi_2$ in the two constraints, hence a deficit angle $\xi_1+\xi_2$ and an R-flux $\half(\xi_1-\xi_2)$, so that $\gamma=2\pi-\xi_1-\xi_2$ and $\vh=-\half(\xi_1-\xi_2)$. On the JT saddle $C=-4\Phi_h\Phb_h$ with $\Phi_h=(\pi+\ha)/\beta$, $\Phb_h=(\pi-\ha)/\beta$, and in the coordinates of Appendix~B,
\begin{equation}
\int\!\sqrt g\;\p_\Phi\p_{\Phb}K=\frac{2\beta\,\kappa\,\xi_1\xi_2}{\xi_1+\xi_2}\;e^{-\xi_1\Phi_h-\xi_2\Phb_h},
\end{equation}
which gives \eqref{eq:Damp}. This treats the insertion as a small perturbation of the saddle. If instead the insertion is kept in the exponent, the saddle moves, and
\begin{equation}\label{eq:backreaction}
\underset{\Phi,\Phb}{\rm ext}\Big[(\pi-\ha)\Phi+(\pi+\ha)\Phb-\beta\,\Phi\Phb-\xi_1\Phi-\xi_2\Phb\Big]
=\frac{\pi^2-\ha^2}\beta-\xi_1\Phi_h-\xi_2\Phb_h+\frac{\xi_1\xi_2}\beta .
\end{equation}
The generic one-defect amplitude of \cite{Turiaci:2023jfa} (the expression above their Eq.~(5.58), after a Poisson resummation over the charge), divided by the disk \eqref{eq:TW37} term by term in $n$, is
\begin{equation}\label{eq:TWgeneric}
\frac{Z_{\text{1-defect}}}{Z_{\rm disk}}\bigg|_n=2w\,e^{-S_0}\,\beta\,\Phi_h\Phb_h\;e^{-\xi_1\Phi_h-\xi_2\Phb_h}\;e^{\xi_1\xi_2/\beta}.
\end{equation}
It has the prefactor of \eqref{eq:Damp} and the exponent of \eqref{eq:backreaction}. The factor $e^{\xi_1\xi_2/\beta}$ by which it differs from \eqref{eq:Damp} is therefore the classical back-reaction of the defect. For $\xi_1=\xi_2=\xi/2$ it is the shift by $\xi^2/4$ familiar from bosonic JT gravity \cite{Witten:2020wvy}. For a chiral insertion, $\xi_2=0$, it is absent, which is why no renormalization of the operator was needed in \eqref{eq:amp}.

The division into F-terms and D-terms is not completely sharp, since an F-term $\delta \cW=\Phi\,h(\Phi)$ and a D-term $K=\Phb\,h(\Phi)$ have the same first-order amplitude. What does not depend on this choice is that, at first order, the index changes only through the values of $\delta \cW$ at the zeros of $\cW$: by \eqref{eq:index} the contribution of a saddle is fixed by the position of its zero, and a zero moves by $-\delta \cW/\cW'$. This is why the factor in \eqref{eq:BPSfactor} does not depend on $\xi$: at this order only $\delta \cW(0)=\eps$ matters.

\end{document}